# Constraints on irreversibility-triggered wavefunction collapse from superconducting-qubit experiments

Jan 2, 2027 · Narasimha Murthy Pasupuleti, Austin, Texas.

(Independent researcher, narasimhamurthyp2026@gmail.com)

## Abstract

Several proposals tie the definite outcome of a quantum measurement to thermodynamic irreversibility, but, as far as we know, none has been tested quantitatively against data. We make the idea precise as a model with one free constant, so that it can be tested; the same methods apply to any proposal of this kind. Each record of a superposition gets a weight equal to how well it tells the branches apart times the heat entropy its carrier produced when absorbed; the superposition collapses once the total weight $\Lambda$ reaches a threshold $\Lambda_c$, either at once (sharp form) or with a probability that grows with $\Lambda$ (smooth form).

We test the model on IBM superconducting qubits in four ways, three of them pre-registered, and find no collapse. Qubit relaxation and a weak-check Zeno echo, replicated on a second qubit pair, exclude the sharp form below $\Lambda_c \approx 26$ on a conservative estimate of the readout entropy (about 180 on a realistic one). A partial-leak quantum eraser with a matched control arm recovers interference as standard quantum mechanics predicts after part of the which-path record has become heat, excluding the smooth form below $\Lambda_c = 65$ (about 455 realistic). A second eraser that made up to 20 digitized copies of the record while the interference was still recoverable found no loss either: if every such warm copy counts, collapse takes on average more than about 58 copies of a typical readout bit. The tests exclude, up to these bounds, an additional, complete collapse of the superposition caused by irreversible records; they do not distinguish an ordinary collapse when a record is read out from no collapse at all. Under the model's primary counting rule, and for the readout efficiencies we consider, a single qubit readout then triggers collapse at most about 88% of the time, so at this bound the model cannot reliably make such a readout definite. Detectors that absorb higher-energy quanta, such as visible light, could carry a much larger weight.

# 1. The question

Every quantum measurement shows exactly one outcome, although quantum mechanics allows a superposition of many. Decoherence explains why the branches stop interfering, but all of them remain in the quantum state [Zurek 2003; Schlosshauer 2007]. Objective collapse models add a real, random reduction; the best known (GRW [Ghirardi, Rimini & Weber 1986], CSL [Pearle 1989], Diósi–Penrose [Diósi 1987; Penrose 1996]) tie it to mass or position and are now tightly constrained [Bassi et al. 2013; Carlesso & Donadi 2025; XENON Collaboration 2026].

An older idea ties definite outcomes to **irreversibility** instead, from Bohr's “irreversible act of amplification” to Prigogine and Petrosky [1987] and Fröhlich's ETH approach [Fröhlich & Pizzo 2022]. Recent proposals say that collapse, real or only apparent, sets in once enough information or entropy has been produced [Tariq 2025; Ivezic 2022/2026; Koizumi 2025], but they rarely say exactly what counts as irreversible, and as far as our literature searches found, none has been tested quantitatively against data. This paper states the idea precisely (Section 2), explains how we tested it on shared cloud hardware without fooling ourselves (Section 3), reports four tests (Sections 4–7), and asks what the bounds mean (Section 8).

# 2. The model

## 2.1 Records, and how well they tell branches apart

A *carrier* is anything that interacts with a system and carries information away: an emitted photon, one of the many photons in a readout pulse, a helper qubit. If a qubit is in a superposition of $|0\rangle$ and $|1\rangle$, the carrier ends in one state if the qubit is $|0\rangle$ and in another if it is $|1\rangle$: it now holds a *record*. The record's quality is the **overlap $F$** of those two carrier states: $F = 1$ means no record, $F = 0$ a perfect one. For mixed carrier states $F$ is the fidelity [Uhlmann 1976], the largest overlap any later operation could restore. Standard quantum mechanics says each record multiplies the qubit's interference visibility by its overlap, $\mathbf{V = V_0 \times F_1 \times F_2 \times \ldots}$ when the records are independent, and no later operation can restore more than that. We take $F$ as a property of the interaction: the overlap the carrier's two states would have if the carrier started in its reservoir's equilibrium state (the field vacuum, or a freshly reset qubit), whatever state it actually happened to be in. Section 2.3 explains why this matters.

To add records up rather than multiply them, each record gets a **distinguishability $\mathbf{d = -2 \ln F}$**. The logarithm is forced up to a constant factor: it is the only kind of measure that is zero for no record, infinite for a perfect one, and adds over independent records. The factor 2 makes d equal to waiting time in units of $T_1$ for qubit relaxation, where $T_1$ is the qubit's energy-relaxation time, the average time an excited qubit takes to lose its energy (Section 4). We write **D** for the summed distinguishability of all records so far.

## 2.2 Heat, and the weight of a record

A record becomes hard to undo when its carrier is absorbed into a reservoir in thermal equilibrium: its energy turns into heat, and undoing the record would mean gathering that heat back. We measure this by the **heat entropy $s = Q / (k_B T)$** produced at first absorption, where $Q$ is the energy delivered and $T$ the reservoir temperature. Each record's weight is $s \times d$, and the total weight is

$$\Lambda = s_1 \times d_1 + s_2 \times d_2 + \ldots$$

The product is what existing experiments demand, because each factor alone fails. **Heat without a record does not decohere:** a trapped ion stayed coherent for longer than the average time it took to scatter 19 photons (about 2,900 $k_B$ once absorbed at room temperature) while the photons carried no information about the qubit [Ozeri et al. 2005], but decohered when they did [Uys et al. 2010]; here $d = 0$. **Records without heat are reversible:** states passed between distant qubits [Kurpiers et al. 2018] or spread over 120 entangled qubits [Javadi-Abhari et al. 2025] kept their coherence, entangled states of up to 27 qubits were disentangled again by running their preparation backwards [Wei et al. 2020; Mooney et al. 2021], and nuclear spins were scrambled and unscrambled in NMR “magic echo” experiments [Rhim et al. 1971]; here $s = 0$. The heat must also belong to the carrier that holds the record: in Section 6.3, unrelated heat does no harm to a full record that is still cold. Heat is counted once, at first absorption: amplifying or copying a record later cannot make it tell the branches apart better, so copies add nothing. Section 7 tests the alternative, that every copy which ends as heat counts.

**What counts as one carrier.** When a record is absorbed as heat, we count each absorbed quantum as one carrier. A readout pulse of many photons is then many carriers, each holding its share of $d$, and its weight is the heat entropy per quantum times the total $d$. This does not depend on how the pulse is divided, whereas counting the whole pulse as one carrier would multiply its weight by its number of photons; our choice is therefore the conservative one. The relaxation and readout bounds have used it throughout. The registered protocol for Test 4 did not, as Section 7 explains.

| Kind of record | Heat entropy s per carrier |
| --- | --- |
| Copy in another qubit | 0 |
| Qubit relaxation (4.5–5 GHz quantum absorbed at 10–50 mK) | about 4.3–24 |
| Ultraviolet photon absorbed at room temperature | about 110–150 |
| Qubit readout, counting only signal lost before the first amplifier | at least 1.44; about 10 realistic |

A readout pulse is first absorbed in the cold, slightly lossy line before the first amplifier, where only the lost fraction $1 - \eta$ of the signal ends up, so $s \approx (1 - \eta) \times \hbar\omega / (k_B T_{cold})$. Here $\eta$ is the measurement efficiency: the fraction of the readout signal that reaches the detection chain and is used, from 0 (all lost) to 1 (none lost). The rest, $1 - \eta$, is lost on the way, mostly absorbed in cables, circulators and other cold components, partly buried in amplifier noise; we count it all as cold loss, which holds for the chains considered. We use the definition of Bultink et al. [2018], $\eta = SNR^2 / (4\beta)$. Here SNR is the separation of the two readout signals divided by their standard deviation, and $e^{-\beta}$ is the factor by which the readout pulse shrinks the qubit’s coherence. In this definition a lossless chain with an ideal phase-preserving amplifier has $\eta = 1$. Because $F = e^{-\beta}$, a readout has $d = 2\beta = SNR^2 / (2\eta)$. IBM does not publish the efficiency $\eta$, so readout-based bounds are quoted twice. The **floor** assumes $\eta \le 0.8$, at least 6 GHz ($\hbar\omega / k_B = 0.288$ K) and $T_{cold} \le 40$ mK, giving $s \ge 0.2 \times 0.288 / 0.04 = 1.44$; the **realistic** value uses $\eta \approx 0.17$, measured in a comparable chain [Bultink et al. 2018], with 7 GHz (0.34 K) and 15–40 mK, giving $s \approx 0.83 \times (8–22) \approx 7–19$; we use $s \approx 10$ as the representative value, which corresponds to a line at about 28 mK. The registered protocols and the repository scripts rounded the floor up to 1.5; here we use 1.44, which lowers the floor bounds by 4% and changes no verdict.

## 2.3 When collapse happens

$\Lambda$ adds up every record made since the system was prepared, and it is computed for the whole superposition, so a carrier that exists in only one branch still counts. We consider two forms with the same constant. In the **sharp form**, collapse happens the first time $\mathbf{\Lambda \ge \Lambda_c}$ and removes all coherence between the recorded branches. In the **smooth form**, the superposition has collapsed with probability $1 - e^{-\Lambda/\Lambda_c}$ by the time the weight reaches $\Lambda$, so on average coherence is multiplied by $e^{-\Lambda/\Lambda_c}$. Equivalently, each run carries its own random threshold, drawn once when the system is prepared, independently of its state, from an exponential distribution with mean $\Lambda_c$, and collapses when $\Lambda$ first exceeds it; unlike multiplying each pair of branches by its own factor, this stays a valid quantum operation for any number of branches. The sharp form shows as a sudden drop, the smooth form as a steady extra loss; each test below says which it can see. In both, only an idealized perfect record ($F = 0$) that produces heat has infinite weight and so always collapses the superposition. A real readout leaves a small overlap, so its weight is finite, and whether one readout collapses is itself a question the data can answer (Section 8).

**Collapse is assumed to be complete.** When it happens, collapse selects one of the recorded branches entirely, even if the record only partly tells them apart. This is a postulate, not a consequence of irreversibility. In a weaker collapse, which only updates the branches according to the record’s outcome, the averages over runs equal those of standard quantum mechanics, so the tests below could not detect it. Our bounds apply to the complete form.

The surviving branch is chosen with Born-rule probabilities, as assumed in GRW and CSL. A collapse rule lets one experimenter signal faster than light to a distant one if its average effect depends on which mixture of states makes up a density matrix, rather than on the density matrix alone [Gisin 1990; Polchinski 1991]. Here the danger comes from one place. If a record's distinguishability were computed from the carrier's actual state, and the carrier started out entangled with a distant system, a distant measurement could change $d$ and so the collapse rate. Fixing $d$ by the interaction acting on the carrier's equilibrium state (Section 2.1) removes this: averaged over runs, the dynamics is then a fixed, linear mixture of projections onto groups of branches, which is the condition for no signaling. In this sense the model, as defined here, is linear on average, like GRW and CSL: a single run still collapses suddenly, but the run-averaged state evolves by a fixed linear rule. Appendix A proves this in general. Like GRW the model is non-relativistic; relativistic collapse models suggest a route [Tumulka 2006; Bedingham 2011]. Finally, $\Lambda_c$ is assumed to be the same for every system: $\Lambda$ is built from information and heat alone, so it singles out no material, mass or size, and one strong record and many weak ones of equal weight should act alike. Comparing Section 5 (many weak records) with Sections 6 and 7 (a few strong ones) tests this, roughly.

## 3. Testing on shared cloud hardware

All tests ran on IBM Heron processors through the free IBM Quantum Open plan, where qubits drift and one bad qubit can fake almost anything. Each protocol for Tests 2–4, its code and its decision rules were dated before its data (Test 1 was an exploratory run that preceded them); every later change was a dated addendum naming the run that prompted it. A *collapse candidate* needs $\Delta\chi^2 \geq 25$ (about $5\sigma$) in favor of collapse and must be reproduced on other qubits; any failed check makes a run *inconclusive*, never a bound. Each analysis was first checked on IBM's noise model with simulated collapses added.

The checks grew out of failures, and all five failed runs are reported. Run 3 hit a qubit with a two-speed $T_1$, which led to a health check before each run. Runs 4 and 6, on ibm_fez, never refocused, which led to interleaved health data, a minimum signal with no records and an echo check before the main job. Run 5 missed a coherence check by 0.016, and Run 7 rejected a healthy qubit against hours-old calibration. None shows a collapse signature, and the replication run (Run 8) gives the same verdict under every earlier version of the rules.

## 4. Test 1: qubit relaxation as a single record

An excited qubit loses its energy by emitting one microwave photon at a random moment; the chance it has not yet emitted after time $t$ is $\mathbf{P = e^{(-t / T_1)}}$, which defines $T_1$, the energy-relaxation time: the average time before the photon is emitted. Start the qubit in the superposition $(|0\rangle + |1\rangle)/\sqrt{2}$ and take the microwave field as the carrier. In the $|0\rangle$ branch nothing can be emitted, so the field stays empty. The $|1\rangle$ branch splits into two parts: with amplitude $\sqrt{P}$ it has not yet emitted, so the qubit is still $|1\rangle$ and the field is still empty; with amplitude $\sqrt{(1 - P)}$ it has emitted, so the qubit has dropped to $|0\rangle$ and the field holds a photon that marks this history. Only the first part can interfere with the $|0\rangle$ branch, so the coherence is multiplied by $\sqrt{P}$: the photon is a record with overlap $F = \sqrt{P}$. With $V = V_0 \times F$ and $d = -2 \ln F$ from Section 2.1,

$$\mathbf{V(t) / V(0) = e^{(-t / 2T_1)} \text{ and } D = t / T_1}$$

since $\sqrt{P} = e^{(-t / 2T_1)}$ and $-2 \ln \sqrt{P} = t / T_1$. The photon carries $\hbar\omega \approx k_B \times 0.22$–$0.24$ K (4.5–5 GHz) and ends as heat in the chip, which we take to be at 10–50 mK (one transmon in a 15 mK refrigerator settled at an effective 35 mK [Jin et al. 2015]; a hotter chip would lower $s$ in proportion), so $s = \hbar\omega / (k_B T) \approx 0.216 / 0.05 \approx 4.3$ up to $0.24 / 0.01 = 24$, and $\Lambda = s \times D$. In the sharp form, coherence would vanish once $D$ reaches $\Lambda_c / s$.

We measured a Hahn echo on qubit 140 of ibm_kingston on 25 October. Each shot runs:

1. **Start** the qubit in $|0\rangle$.
2. **Quarter turn:** a pulse puts it into an equal superposition of $|0\rangle$ and $|1\rangle$. This creates the coherence we look for.
3. **Wait t/2.** The qubit may emit its photon at any moment; each emission is a record that ends as heat.

4. **Echo pulse:** a half-turn flip. Slow frequency drifts during the first wait are reversed during the second, so they cancel; relaxation cannot be undone this way.
5. **Wait another t/2.**
6. **Read the coherence:** a final quarter turn at one of 8 phase settings, then measure. This turns whatever coherence is left into a measurable change in $P_0$, the chance of finding $|0\rangle$.

Across the 8 phases $P_0$ traces a wave, $P_0 = 0.5 + (V/2) \times \cos(\text{phase} - \text{offset})$, whose height is the visibility V: a full swing means full coherence, no swing means none. The offset is fixed from the early delays, so with no coherence V scatters around zero rather than a false positive floor. We took 2,000–5,000 shots per phase at $D = 0.5$ to 8, and measured $T_1$ in the same session (233 µs) to convert t into D.

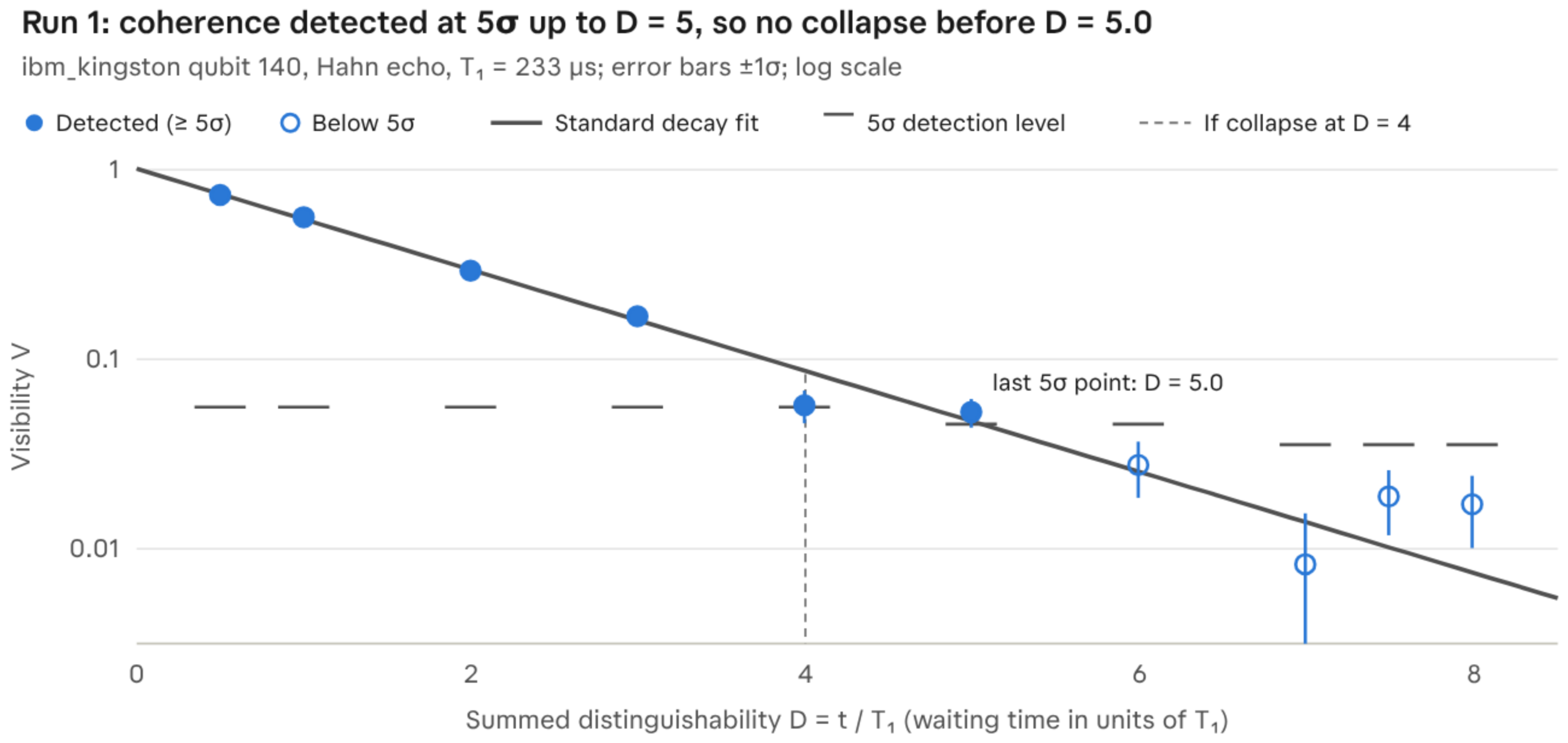

**Figure 1.** Measured echo visibility (blue) against $D = t/T_1$, on a log scale where the standard decay is a straight line. Filled points are detected at $5\sigma$ or more; short gray bars mark each point's $5\sigma$ level. A sharp collapse at $D = 4$ (dashed) would have put the points at $D = 4$ and 5 at zero. The low point at $D = 4$ ($2.7\sigma$ below the fit) is followed by points back on the line, which a permanent collapse would not allow; $\chi^2 = 14.3$ for 8 degrees of freedom.

Coherence was present at $5\sigma$ up to $D = 5.0$, so no sharp collapse happened before $\Lambda = s \times 5.0 \geq 4.3 \times 5.0 \approx 21$. This excludes the sharp form below **$\Lambda_c = 21$** with the lowest relaxation entropy (120 with the highest).

The smooth form is limited more strongly by the rule $T_2 \leq 2T_1$, where $T_2$ is the coherence time: the time over which the qubit's superposition fades, measured by a Hahn echo.

Relaxation alone gives $T_2 = 2T_1$; anything else that removes coherence makes $T_2$ shorter. The argument has four steps:

1. **Extra decay from collapse.** In the smooth form, coherence is multiplied on average by $e^{(-\Lambda/\Lambda_c)}$. With $\Lambda = s \times t / T_1$ this is $e^{(-s t / (\Lambda_c T_1))}$: an extra decay rate $s / (\Lambda_c T_1)$, on top of the $e^{(-t / 2T_1)}$ from relaxation above.
2. **The total decay rate.** The measured coherence then decays at the rate $1/T_2 = 1/(2T_1) + 1/T_\varphi + s / (\Lambda_c T_1)$, where $1/T_\varphi$ is ordinary dephasing.
3. **Ordinary dephasing cannot be negative.** Setting $1/T_\varphi \geq 0$ gives $s / (\Lambda_c T_1) \leq 1/T_2 - 1/(2T_1)$, that is $s / \Lambda_c \leq T_1/T_2 - 1/2$.
4. **Put in the numbers.** Run 1 measured its own decay: the echo visibility fell as $e^{(-b D)}$ with $b = T_1/T_2 = 0.614 \pm 0.025$. The error combines the fit ($\pm 0.016$, widened to $\pm 0.021$ because $\chi^2 = 14.3$ for 8 degrees of freedom) with the 2% uncertainty of $T_1$ ($\pm 0.013$). The one-sided 95% limit is $b < 0.655$, so $s / \Lambda_c < 0.655 - 0.5 = 0.155$, that is $\Lambda_c > s / 0.155$. With the lowest relaxation entropy, $s = 4.3$, the smooth form is excluded below **$\Lambda_c = 27$** ($4.3 / 0.155 = 27.7$, rounded down); with the highest, $s = 24$, below 154. IBM's calibration of the same qubit two days later ($T_1 = 306$ µs, $T_2 = 538$ µs, so $T_1/T_2 = 0.57$) points the same way, but it comes without errors, so we do not use it.

For the sharp form this test cannot go much further: by $D = 7$ the coherence is about 0.03, so a collapse would change almost nothing. A better test keeps the coherence large when collapse would act.

## 5. Test 2: the weak-check Zeno echo

The second test builds record weight in many small steps while the qubit stays coherent, so that a sharp collapse would cause a large, sudden change; it makes quantitative ITC's suggestion that many weak measurements might add up to trigger collapse [Ivezic 2022/2026]. A **system** qubit S is watched for collapse, and a **helper** qubit A makes the records. Each shot runs:

1. **Start** S in $|0\rangle$.
2. **Repeat N times:**
   a. **Nudge:** rotate S by $1.6/N$ radians (1.6 radians in total, roughly halfway to $|1\rangle$).
   b. **Peek:** rotate A by an angle $\varphi$ only when S is $|1\rangle$. A's two possible states then overlap by $F = \cos \varphi$: a partial record of S.
   c. **Wipe:** reset A so it is ready for the next peek. On IBM hardware a reset measures A, so each peek becomes a record with the readout entropy of Section 2.2.

3. **Echo:** rotate S back by $-1.6$ radians, then measure it.

Repeating 3,000 times gives $P_0$, the chance that S returned to $|0\rangle$. Each peek is a record with $F = \cos \varphi$, so $d = -2 \ln \cos \varphi$, and N equal peeks give $D_rec = -2N \ln \cos \varphi$. Choosing the target $D_rec$ and solving for the angle gives $\boldsymbol{\cos \varphi = e^{\wedge}(-D_rec / 2N)}$; we run $D_rec = 0, 1, \ldots, 20$ (for $N = 16$, $\varphi = 39°$ at $D_rec = 8$ and $58°$ at 20). S also relaxes during the sequence. If one check takes a time $\tau$ (mostly the reset), the whole sequence lasts $N\tau$, and by Test 1 relaxation adds $D = N\tau / T_1$: about 0.13 for $N = 16$ and 0.26 for $N = 32$ in Run 8, where $T_1 \approx 330$ µs. So $D = D_rec + N\tau/T_1$. For example, at $D_rec = 8$ with $N = 16$, each peek has $d = 0.5$ and readout entropy $s \geq 1.44$, adding at least 0.72; sixteen peeks give 11.5, and relaxation adds $0.13 \times 4.3 \approx 0.6$, so $\Lambda \geq 12.1$. In general, $\Lambda \geq 1.44 \times D$, and about $10 \times D$ realistically.

**What each theory predicts.** With no peeks the echo returns S to $|0\rangle$ ($P_0 \approx 0.96$). In standard quantum mechanics each peek removes a little coherence, so $P_0$ falls smoothly towards about 0.55, not 0: strong peeks hold S near $|0\rangle$ (the Zeno effect), and the echo then turns it a quarter turn to the equator, where $|0\rangle$ and $|1\rangle$ are equally likely. With a sharp collapse at $D^* = \Lambda_c / s$, the remaining coherence vanishes at once and $P_0$ drops suddenly towards 0.5. Because the nudges keep creating fresh coherence, the drop is large: about 0.11 at $D^* = 7$ and still 0.04 at $D^* = 18$, four times the $\pm 0.009$ error per point. Every circuit runs with $N = 16$ and $N = 32$: a real collapse must appear at the same D for both, whereas hardware faults depend on the number of gates.

**Analysis.** All 21 points for each N are measured on the IBM chip. We compare them with two predictions, both computed on an ordinary computer. The no-collapse prediction is a step-by-step calculation of standard quantum mechanics for this chip. It includes relaxation and four unknown settings (extra dephasing, depolarization, contrast, offset), which we adjust until the curve matches the data as closely as possible. Run 8, taken under a later version of the protocol, also adjusts a fifth setting: the frequency drift left after correction, within its measured error. The 21 points therefore leave 17 degrees of freedom in Run 2 and 16 in Run 8. The collapse prediction is the same calculation plus a sharp collapse at $D^*$. We would claim a collapse only if the collapse prediction fits better by $\Delta\chi^2 \geq 25$, at the same $D^*$ for both N. If that never happens, a threshold $D^*$ is ruled out when it fits worse by $\Delta\chi^2 \geq 25$. The bound is the largest $D^*$ up to which every threshold is ruled out, counting only thresholds that would affect at least three points. Before the hardware run, we tested this analysis on IBM's simulator, which copies the chip's noise. With no collapse it reported none in 6 of 6 runs, and when we planted a collapse it found it at the right $D^*$.

**Result.** Two runs passed every check: Run 2 (pair 140–141, 27 October) and its pre-registered replication, Run 8 (pair 59–55, 5 November). With no records, $P_0$ was 0.94 and 0.90 ($N = 16$ and 32) in Run 2, and 0.96 and 0.93 in Run 8. The standard model fits both ($\chi^2$

= 21.4 and 20.9 for 17 degrees of freedom; 23.6 and 17.2 for 16), and adding collapse improves neither.

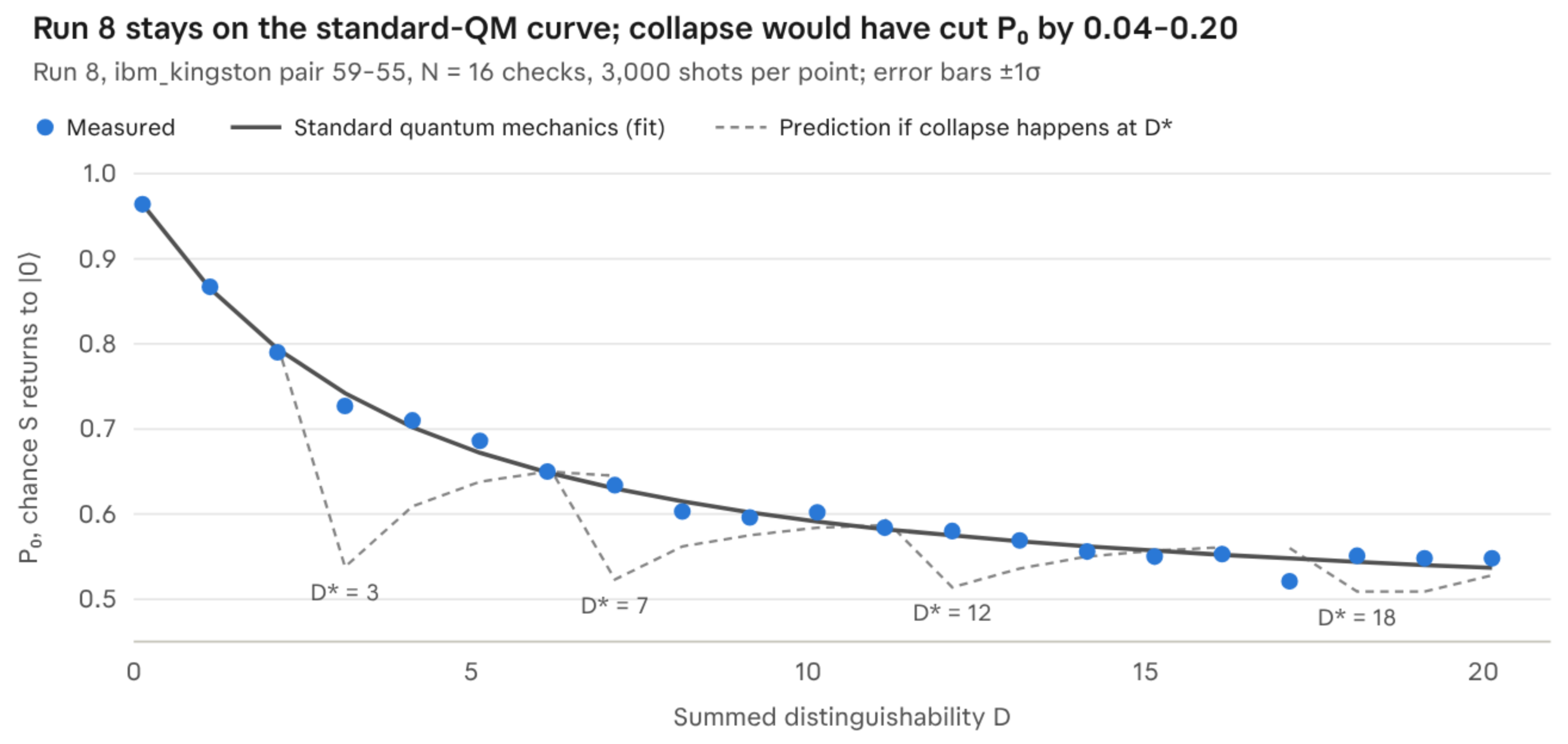

**Figure 2.** Run 8: return probability (blue) against D for $N = 16$, with the standard fit (solid) and the best-case collapse prediction for four example thresholds (dashed). Each collapse curve would dip just after its $D^*$; the data never do. $N = 32$ looks the same.

Every threshold from $D^* = 1$ to 18 is excluded: in Run 8 collapse fits worse by $\Delta\chi^2 = 4,215$ at $D^* = 1$, 995 at 5, 353 at 8, 169 at 12 and 88 at 18, and Run 2 is similar. One $N = 16$ point near $D = 17$ lies $3\sigma$ low, but $N = 32$ shows nothing there and the next point is back on the curve. The bound stops at 18 because of the three-point rule. With $\Lambda \geq 1.44 \times D$ and $D = 18$, this excludes the sharp form below **$\Lambda_c \approx 26$** ($1.44 \times 18 = 25.9$; about 180 realistic). The smooth form is different. Its random threshold gives no sudden drop, only a small extra loss of coherence spread over every D, which looks just like ordinary dephasing. The fit already lets extra dephasing vary to cover the chip's own noise, so it would absorb this loss, and we could not tell collapse from a slightly noisier chip. Test 2 therefore says little about the smooth form; the $T_2$ rule and the erasers (Tests 3 and 4) constrain it instead.

## 6. Test 3: a partial-leak quantum eraser

The first two tests watch coherence fade as records pile up. The third asks a question only a model like this one raises: **once part of a which-path record has turned into heat, can the interference still be restored?** Quantum erasers restore interference by undoing a which-path record [Scully & Drühl 1982], and the trade-off between which-path information and visibility is quantitative [Englert 1996]. If a fraction p of a reversible which-path record has leaked elsewhere, the best visibility any erasure can recover is **$V = \sqrt{(1 - p)}$**, whether or not the leaked part was ever looked at [Miatto et al. 2014]. In our model, a leaked part absorbed as heat adds weight and may trigger collapse, so the restored visibility falls below $\sqrt{(1 - p)}$. Partial which-path erasers have run on IBM qubits before [Cruz & Fernández-Rossier 2021]; new here are the leak into a heat-producing record, the matched control and the bound.

## 6.1 Circuit and predictions

Four qubits are used: a **path** qubit S, a **record** qubit C that holds a reversible which-path copy, a **bath** qubit A that receives the leak, and a **dummy** qubit (called D in the repository) that is read out the same way but holds nothing. C has S, A and the dummy as its three neighbors, so A and the dummy sit symmetrically.

Every circuit is run in two versions, called **arms**, which differ only in *when* A is read out. In the **mid arm**, A is read in the middle of the circuit, before the erasure, so its share of the which-path record turns into heat first; this is where the model predicts lost interference. In the **late arm**, A is read only at the end, after the erasure, so nothing can change; to give both arms the same disturbance, the dummy is read in the middle instead. Comparing the two arms isolates the effect of reading A early. Each shot runs:

1. Put S into an equal superposition with a phase $\varphi$ of 0 or $\pi$.
2. **Copy:** a CNOT from S to C. C now holds a full which-path record, but without heat, so it can still be erased.
3. **Leak:** a controlled rotation from C to A, then a CNOT from A back to C, moving a fraction $p$ of the which-path information into A.
4. **Mid-circuit readout:** in the *mid* arm, measure A now, so its share of the record becomes heat; in the *late* arm, measure the dummy at that moment and leave A to the end.
5. **Erase and read:** a Hadamard on C and on S, then measure S and C, together with whichever of A and the dummy has not yet been read (A in the late arm, the dummy in the mid arm). In the late arm, A's share of the record therefore turns into heat only after the erasure. $V = P(\text{S and C agree} \mid \varphi = 0) - P(\text{S and C agree} \mid \varphi = \pi)$.

The arms differ only in whether the readout pulse next to C lands on the qubit holding the leak. We run $p = 0$, 0.2, 0.36, 0.5, 0.7 and 0.9, both phases and both arms: 24 circuits.

Where $\sqrt{(1 - p)}$ comes from: in the path-1 branch the leak moves C's mark into A with probability $p$ (the rotation angle $\theta$ sets $\sin^2(\theta/2) = p$). Looking at A alone, it is $|0\rangle$ in the path-0 branch, and in the path-1 branch it is $|1\rangle$ with probability $p$ and $|0\rangle$ otherwise. The overlap of these two states of A is $F = \sqrt{(1 - p)}$. Erasing C undoes C's share of the record, but nothing done to S and C can undo A's share, so at most $V = \sqrt{(1 - p)}$ comes back [Miatto et al. 2014], in **both** arms: measuring A earlier or later cannot change the statistics of S and C.

In the smooth form the timing matters. A's record has $d = -2 \ln \sqrt{(1 - p)} = -\ln(1 - p)$, and once A is read out it carries heat entropy $s$, so its weight is $\Lambda = -s \ln(1 - p)$. The chance that no collapse happened is $e^{(-\Lambda/\Lambda_c)} = (1 - p)^{(s/\Lambda_c)}$, and a run that collapsed keeps no interference. In the mid arm A is read before the erasure, so on average $V_{mid} = \sqrt{(1 - p)} \times (1 - p)^{(s/\Lambda_c)}$; in the late arm the erasure comes first, so $V_{late} = \sqrt{(1 - p)}$. Dividing:

$$\mathbf{V_{mid} / V_{late} = (1 - p)^{(s / \Lambda_c)}}$$

The observable $r(p)$ is this ratio divided by its value at $p = 0$, which removes any fixed difference between the arms. Standard quantum mechanics predicts $r = 1$ at every $p$; collapse makes it fall by about $-\ln(1 - p) \times s / \Lambda_c$ ($2.3 \times s / \Lambda_c$ at $p = 0.9$), a loss of recoverable coherence that ordinary noise finds hard to imitate. The sharp form predicts nothing here: the largest mid-arm weight, at $p = 0.9$, is about 3.3 (23 realistic), below what Tests 1 and 2 already exclude. The eraser therefore tests the smooth form.

## 6.2 Rules, and what the pilots changed

Protocol E1 was registered on 7 November 2026, before any eraser data. A pilot checks the qubits and never enters the verdict; the main run gives 20,000 shots per circuit in interleaved blocks. The run is inconclusive unless four checks pass: **signal** ($V$ at $p = 0$ at least 0.75 in both arms), **matched arms** (agreement at $p = 0$ within 0.03 or $3\sigma$), **standard shape** (the late arm follows $\sqrt{(1 - k p)}$, with leak calibration $k$ between 0.8 and 1.2) and **stability** (the blocks agree). A collapse fit beating $r = 1$ by $\Delta\chi^2 \geq 25$ would be a candidate; otherwise the one-sided 95% limit on $s / \Lambda_c$ gives the bound. In simulation, collapse injected at $\Lambda_c = 30$, 100, 300 and 1,000 ($s = 10$) was found at $59\sigma$, $21\sigma$, $8.6\sigma$ and $1.8\sigma$, and a null run gave $\Lambda_c >$ 85–155 (floor).

Three things changed after the pilots, each by a dated addendum before any main-run data:

- **Device.** The first pilot sat in the ibm_kingston queue for over 24 hours and was canceled; the protocol was amended to allow another device, but every job that produced data ran on ibm_kingston.
- **Signal check.** The next pilot (qubits 36, 41, 42, 40) gave $V \approx$ 0.82–0.84 at $p = 0$, below the 0.85 first registered. That value came from the noise model, while the check exists to catch runs with no coherence at all ($V$ near 0, as in Runs 4 and 6), so we lowered it to 0.75; the pilot still counted as failed.

- **Mismatched arms.** Two pilots showed the arm measuring A keeping about 3% more visibility than the arm measuring the dummy, at every p including 0: the opposite sign to collapse. Swapping which physical qubit plays A and which plays the dummy reversed the offset (0.993 against 1.035), so it belongs to the qubits. The main run was therefore done in both assignments and pooled, so the offset cancels.

## 6.3 Result

The main run on 9 November used qubit 38 as S, 49 as C, and 50 and 48 as A and the dummy in both assignments (two jobs of 10,000 shots per circuit). All checks passed: V at $p = 0$ was 0.845 and 0.847; the blocks agreed; the arms matched at $p = 0$ to $1.0025 \pm 0.0045$ pooled (1.021 and 0.985 separately); and the late arm gave $k = 1.005$.

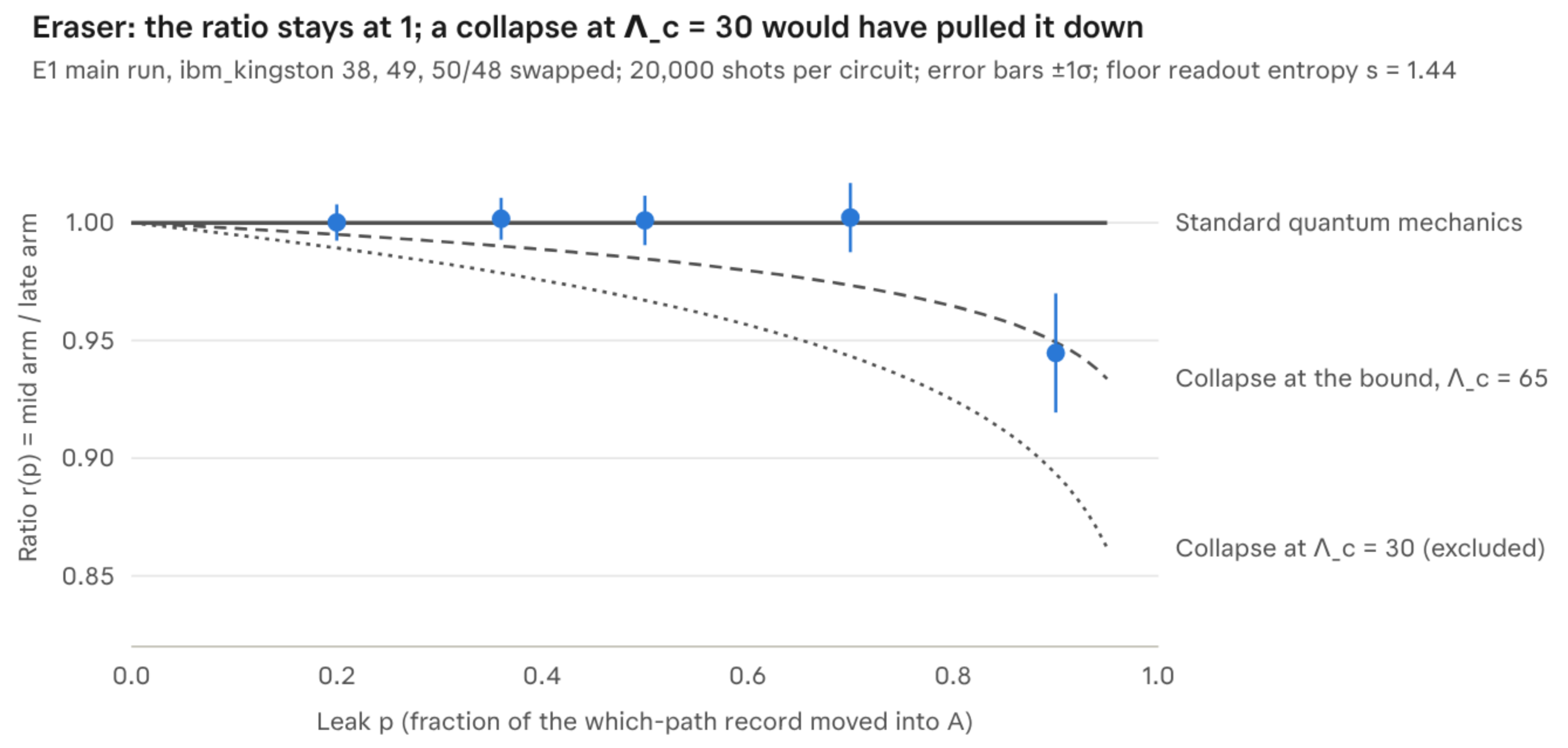

**Figure 3.** The eraser result. Blue points: the measured ratio $r(p)$ of interference in the mid arm (A read before erasing) to the late arm (A read after), normalized at $p = 0$. Solid line: standard quantum mechanics, $r = 1$ at every leak. Dashed: the smooth-form collapse at the 95% bound, $\Lambda_c = 65$. Dotted: collapse at $\Lambda_c = 30$, which the data clearly exclude. All values use the floor readout entropy $s = 1.44$.

Errors grow from 0.008 at small p to 0.025 at $p = 0.9$. Only the last point departs from 1, by $2.2\sigma$, and the collapse fit improves on standard quantum mechanics by $\Delta\chi^2 = 1.5$, far below 25. The verdict is **null**: the smooth form is excluded below $\mathbf{\Lambda_c =} 65$ with the floor readout entropy and below about 455 with the realistic one. In plain words: even when 90% of the which-path record had leaked into a qubit that was read out, and so turned into heat, before the erasure, the remaining interference came back as well, within the errors, as when that readout came afterwards.

**Correction to the registered analysis.** All five values of $r(p)$ are divided by the same $p = 0$ measurement, so they share its error. The registered analysis treated that error as independent at each leak and gave $\Lambda_c > 78$ (543 realistic). In simulated experiments its 95% limit missed the true value about 9% of the time; with the shared error included, the figure is 5%. We made this correction after the data were taken; it weakens the bound.

**Each assignment on its own.** Writing $x = s / \Lambda_c$, the two assignments give $x = 0.008 \pm 0.011$ and $0.010 \pm 0.011$, so neither shows a significant trend with $p$. At $p = 0.9$ they give $r = 0.951 \pm 0.036$ and $0.939 \pm 0.036$. This test uses two phases, so it cannot separate a sideways shift of the fringe from a loss of height; Test 4 uses four and can.

**Unrelated heat does no harm.** The circuits with $p = 0$ hold a result of their own. C carries a full which-path record, still cold, while another qubit that holds no record is read out and produces heat. The interference still came back, with $V \approx 0.85$ in both arms. So the heat of one carrier cannot be combined with the record of another: a rule that multiplied the total heat by the total distinguishability would have predicted no interference here.

**Could a hardware offset hide a collapse?** An offset that is the same at every $p$ cancels when $r$ is normalized at $p = 0$, and in the pilots it was about 3% at every $p$. One that belongs to a particular qubit cancels between the two assignments. Larger leaks make A read 1 more often, but those shots are in the path-1 branch and carry no fringe (Section 7.1). An offset that grows with $p$ and hides a collapse would also have to do so on the second layout (Section 7); we consider this unlikely but cannot exclude it.

## 7. Test 4: do warm copies count? A many-copy eraser

Section 2.2 counts a record's heat once, where its carrier is first absorbed. The natural alternative counts every copy that ends as heat, including the digitized copies of a readout result in the room-temperature control electronics. How much weight each copy adds depends on what counts as one carrier. The registered protocol took the whole heat of a bit, $s \approx 10^5$ (about $10^{-15}$ J at 300 K gives $2.4 \times 10^5$, rounded down). The rule of Section 2.2 counts single quanta instead, and the heat per quantum inside a room-temperature circuit is not known well enough to give $s$ a value. We made this correction after the data were taken. We therefore give the main result as a number of copies, which does not depend on $s$, and quote $\Lambda_c$ only under the registered counting. Warm copies exist only after the result has been digitized, possibly after the interference in Section 6.3 had already been measured. We therefore repeated the eraser, pre-registered as protocol E3 on 16 November 2026, making the copies deliberately while the interference was still recoverable.

## 7.1 Circuit and predictions

The qubits are as in Section 6.1: path S, record C, bath A and the dummy, with A and the dummy placed symmetrically next to C. The leak is fixed at $p = 0.865$. At that value a given $s / \Lambda_c$ changes $r$ the most for a given number of shots; larger leaks lose more visibility than they gain in signal. Each shot runs:

1. Put S into an equal superposition with a phase $\varphi$ of 0°, 90°, 180° or 270°, and copy it into C with a CNOT.
2. **Leak** a fraction $p$ of the which-path record from C into A, as in Section 6.1.
3. **Readout slots.** There are 1 or 20 slots of about 3 μs. In each of the first $M$ slots, the mid arm measures A and the late arm measures the dummy. After each readout, if the result is 1, an X pulse, a 100 ns wait and a second X pulse are applied to the other ancilla (the dummy in the mid arm, A in the late arm). The controller cannot apply this conditional pulse until it has digitized the result, so each readout leaves a warm digital copy before the next slot begins. The two pulses leave the ancilla as it was. Slots after the $M$-th are idle waits of the same length. The pulses fire far more often in the mid arm (whenever A reads 1, about 43% of shots at $p = 0.865$) than in the late arm (only on readout errors, about 1%). This cannot imitate collapse: A reads 1 only in the path-1 branch, which it marks completely, so those shots carry no fringe, and any crosstalk shifts them by an amount that does not depend on $\varphi$, which the four-phase visibility ignores. A future run could pulse after both outcomes (X–wait–X after a 1, Y–wait–Y after a 0) to make the arms identical.
4. **Protect S and C.** At the end of every slot, both get a pulse, alternating X and Y. The 20 pulses together do nothing, but they cancel slow noise on S and C during the wait (dynamical decoupling [Viola, Knill & Lloyd 1999]).
5. **Erase and read:** a Hadamard on C and on S, then measure S, C and the ancilla not yet read.

Four conditions, both arms, two leaks ($p = 0$ and $0.865$) and four phases give 64 circuits:

| Condition | Readouts $M$ | Slots | Duration | Role |
| --- | --- | --- | --- | --- |
| One readout, no wait | 1 | 1 | about 3 μs | repeats Test 3 |

| Condition | Readouts M | Slots | Duration | Role |
| --- | --- | --- | --- | --- |
| One readout, 60 µs | 1 | 20 | about 60 µs | time control |
| 10 readouts | 10 | 20 | about 60 µs | more copies |
| 20 readouts | 20 | 20 | about 60 µs | most copies |

The last three last the same time, so they differ only in the number of copies.

**Measuring the copies' weight.** Each readout bit of A is a copy of A's share of the record, and its distinguishability is found from the data.

- Let $e$ be the chance that the bit reads 1 when no leak was made ($p = 0$), and $u$ the chance that it reads 1 in the branch that holds the record.
- The bit's two possible statistics then overlap by $F = \sqrt{(1 - e)(1 - u)} + \sqrt{e u}$, and $d = -2 \ln F$.
- A condition's weight is the sum over its copies, $W = d_1 + d_2 + \ldots$

This counts A's relaxation and any readout errors as they actually happen, rather than assuming them.

**Visibility at four phases.** $V$ is the height of the fringe, found from all four phases: $V = \sqrt{(q_0 - q_{180})^2 + (q_{90} - q_{270})^2}$, where $q$ is the chance that S and C agree. Unlike the two-phase visibility of Section 6, it does not change if the fringe shifts sideways, which a long wait does (Section 7.2). We find $V$ for each assignment separately and average the two, because their fringes sit at different angles (Section 7.3).

**Predictions.** As in Section 6.1, $r$ is the ratio of mid-arm to late-arm visibility at $p = 0.865$, divided by its value at $p = 0$.

- Standard quantum mechanics predicts $r = 1$ in every condition.
- If every copy that ends as heat counts, a condition's copies carry weight $s \times W$, and the smooth form predicts $\mathbf{r = e^{(-x W)}}$ with $x = s / \Lambda_c$: a loss that grows with the number of copies at fixed duration.
- A loss in the one-readout, 60 µs condition but not in the one with no wait would instead point to heat released over time, or to an effect of the wait itself.

**What this test can and cannot see.** If the readouts cause no collapse, the copies become entangled with S, C and A together. The recovered interference then comes only from the part of the state in which A, and so every copy, reads 0 (readout errors aside), and its height is $\sqrt{1 - p} = 0.37$ at $p = 0.865$, before hardware losses. If instead the first readout of A collapsed the state according to its result, the fringe would have height $2\sqrt{(1 - p)} / (2 - p) = 0.65$ in the $1 - p/2 = 57\%$ of shots that read 0 and no height in the rest, which averages to the same 0.37. So $r = 1$ in both cases, and the test cannot tell them apart. It constrains only a complete collapse (Section 2.3), which selects one branch of S even when every copy reads 0, and so leaves no interference.

## 7.2 Rules, and what the pilots changed

Protocol E3 was registered on 16 November 2026, before any main-run data, with the code frozen by checksum. The order was: simulation; a failed pilot of an earlier design and coherence checks, which led to the changes listed below; the first pilot of the final design; registration; the second pilot; and the main run. The run is inconclusive unless five checks pass in every condition:

- **signal:** $V$ at $p = 0$ at least 0.40 in both arms;
- **matched arms:** agreement at $p = 0$ within 0.03 or $3\sigma$;
- **standard shape:** leak calibration $k$ between 0.8 and 1.2 in the late arm;
- **stability:** the blocks agree;
- **record present:** the first copy has $d \geq 1.0$.

The collapse fit is joint over the four conditions. A gain of $\Delta\chi^2 \geq 25$ would make a candidate, which would also have to grow with $W$ and replicate on other qubits. Otherwise the one-sided 95% limit on $x$ gives the bound.

Before the data we also fixed a stopping point. A typical readout passes its result through roughly $10^2$–$10^3$ heat-producing copies, a weight of about $3 \times 10^7$ to $3 \times 10^8$. So if the result were null with $\Lambda_c > 10^8$ (warm copies counting), we would regard the model as failing to explain definite outcomes. This target came from the physics, not from what we could reach. It uses the registered counting, as do the other warm-copy values of $\Lambda_c$ in this subsection; without reference to $s$, it means a collapse that takes more than about 300 copies on average.

In simulation, a collapse injected at $x = 0.005$ was found at $\Delta\chi^2 \approx 100$ and recovered within its error, and a null run gave $\Lambda_c > 2 \times 10^8$. The chip is about 3.5 times less precise than that simulation for the same total number of shots, with an error on $x$ of 0.0021 instead of 0.0006, for three reasons: after 60 μs it keeps a visibility of about 0.6 instead of 0.95; 20 copies carry a measured weight of 19 instead of 32, because A relaxes; and measuring $V$ at four phases instead of two (below) spreads the shots over twice as many circuits. At the chip’s precision a collapse at $x = 0.005$ would give only $\Delta\chi^2 \approx 6$, reaching $\Delta\chi^2 = 25$ takes $x \approx 0.01$ ($\Lambda_c \approx 10^7$), and a null result should give a bound of about $2$–$3 \times 10^7$, below the stopping point. Free computing time and coherence set this limit. Twenty copies take 60 µs and already cost a third of the visibility; at the same rate, 100 copies would leave only about 0.1. Reaching the stopping point with 20 copies would take roughly 30 times more shots than the main run. The protocol file in the repository gives the same expected bound, estimated from the pilot data.

The hardware led to these design choices, all made before registration:

- **Coherence over the wait.** The pilot of the earlier design (qubits 64, 63, 56, 62, with two echo pulses) kept only about a quarter of the interference after 60 µs, in both arms and with or without copies. We required $T_2 \geq 150$ µs on S and C and $T_1 \geq 200$ µs on all four qubits, and replaced the two pulses with the 20-pulse sequence.
- **A phase shift, not a loss.** On the new qubits (150, 151, 138, 152), a check at four phases showed that most of the remaining drop was a 37° shift of the fringe during the wait. The true fringe height was 0.55, about what $T_2$ predicts, and the same with and without readouts. We therefore measure $V$ at four phases, and lowered the signal check from 0.60 to 0.40, which still rejects a run with no coherence.
- **Counterbalancing** was used from the start, as in Section 6.2.

The final design had two pilots, one just before registration and one just after it. Neither pilot's data enters the verdict, and no registered rule changed after the first. Section 7.3 describes a correction made after the main run.

## 7.3 Result

The main run on 16 November used qubit 150 as S, 151 as C, and 138 and 152 as A and the dummy in both assignments: two jobs of 5,000 shots per circuit, 10,000 pooled, about 100 seconds of QPU time each. All checks passed in every condition. $V$ at $p = 0$ was 0.89 with no wait and 0.60–0.61 in the others; the arms matched at $p = 0$ within 1% ($0.998 \pm 0.009$ to $1.010 \pm 0.013$); $k$ was 0.99–1.01; the blocks agreed; and the first copy carried $d \approx 1.4$–$1.5$. With $r$ as defined in Section 7.1, at $p = 0.865$:

| Condition | Copies' weight $W$ | $r$ |
| --- | --- | --- |
| One readout, no wait | 1.4 | $1.041 \pm 0.032$ |
| One readout, 60 µs | 1.4 | $0.992 \pm 0.044$ |
| 10 readouts, 60 µs | 11.5 | $0.985 \pm 0.043$ |
| 20 readouts, 60 µs | 19.0 | $0.955 \pm 0.046$ |

Fitting $r = e^{-x W}$ gives $x = 0.002 \pm 0.002$ ($\Delta\chi^2 = 0.8$): no significant loss that grows with the number of copies, and none with time. The one-sided 95% limit is $x < 0.0053$. One copy of a typical readout bit has $d \approx 3.2$ (Section 8), so if every warm copy counts, collapse takes **more than about 58 copies on average** ($1 / (0.0053 \times 3.2)$). This result does not depend on $s$. With the registered counting, $s \approx 10^5$ per copy, it corresponds to $\Lambda_c > 1.8 \times 10^7$; counting single quanta would lower that value, because each quantum carries far less heat than a whole bit. The stopping point fixed in advance, $10^8$ or about 300 copies (Section 7.2), was not reached: the result narrows the warm-copy rule but does not rule it out as an explanation of definite outcomes. The first condition on its own repeats Section 6.3 on qubits not used there and gives $\Lambda_c > 77$ (about 540 realistic), in agreement. Its $r = 1.04 \pm 0.03$ at $p = 0.865$ suggests that the low point at $p = 0.9$ in Section 6.3 was a fluctuation. Heat released more than 60 µs after a readout (stored results, network traffic) is not tested.

**Correction to the registered analysis.** The registered analysis pooled the counts of the two assignments before finding $V$. Their fringes sit at different angles, so pooling cancels part of the height, and by different amounts in the two arms. It gave $x < 0.0045$, about 70 copies, or $\Lambda_c > 2.2 \times 10^7$. In simulated experiments with the measured angles, that 95% limit missed the true value 11–12% of the time, against 5–6% when $V$ is found for each assignment and then averaged. We made this correction after the data were taken; it weakens the bound.

**Does the fringe shift?** The four phases also give the sideways shift of the fringe. In an exploratory analysis made after the data were seen, we took the shift in the mid arm minus the late arm at $p = 0.865$, and subtracted the same difference at $p = 0$. It is $+1.7° \pm 1.8°$ for one readout with no wait, $+4.8° \pm 2.7°$ for one readout with the wait, $-0.3° \pm 2.6°$ for 10 readouts and $-1.0° \pm 2.9°$ for 20, all consistent with zero. The shifts common to both arms are large (about 41° with no wait and 79° with it) and change with $p$ by up to 16°, which we attribute to gate calibration.

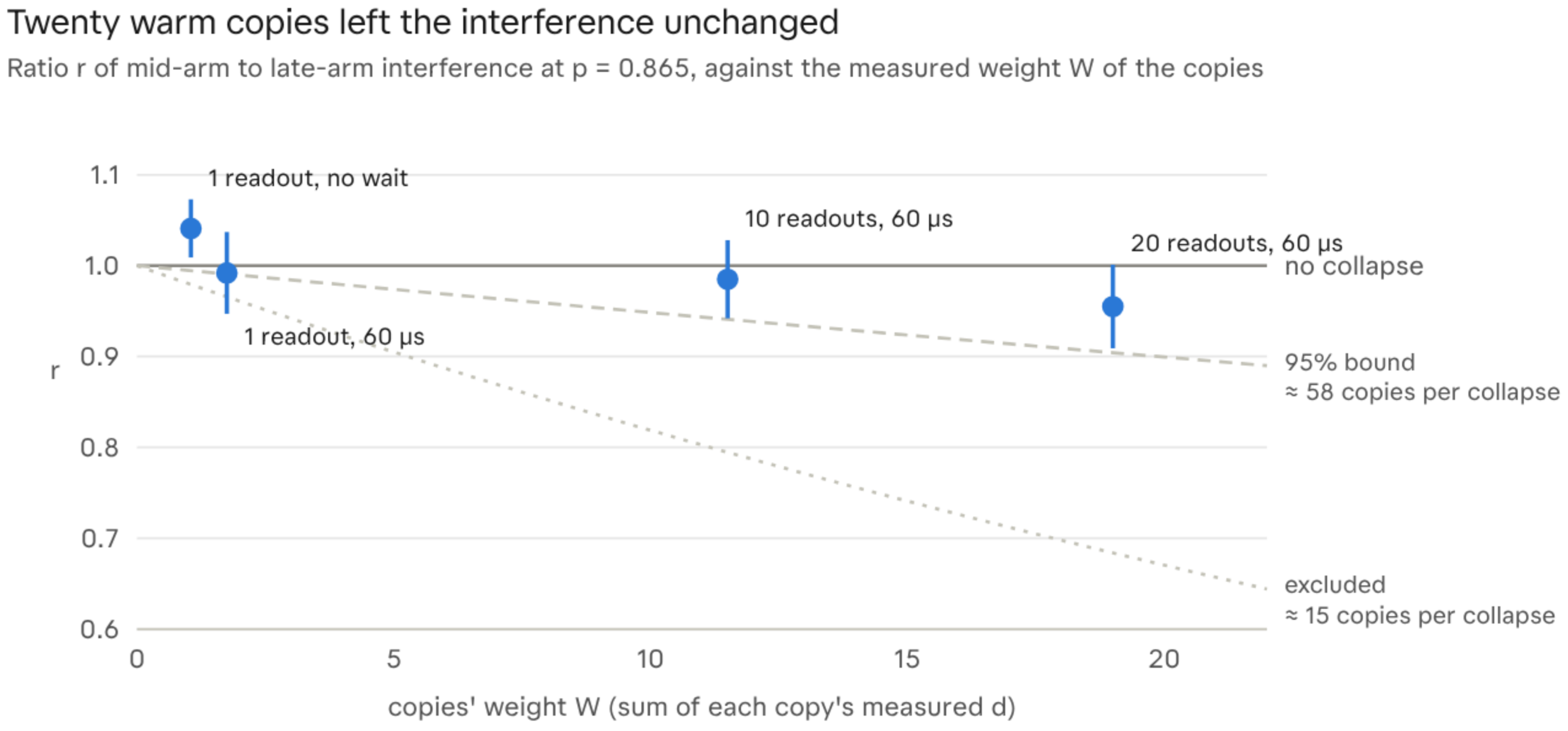

**Figure 4.** The many-copy eraser. Blue points: the measured ratio $r$ of interference in the mid arm (copies made while the interference was still recoverable) to the late arm, against the measured weight $W$ of the copies; the two one-readout points are drawn slightly apart. Solid line: standard quantum mechanics, $r = 1$. Dashed: the smooth-form collapse at the 95% bound if every warm copy counts ($x = 0.0053$, about 58 copies of a typical bit per collapse). Dotted: $x = 0.02$, about 15 copies per collapse, which the data exclude.

## 8. What the bounds mean

No complete collapse was seen in any test. The two forms of the model are limited by different tests (Figure 5): the sharp form by the sudden drops Tests 1 and 2 look for, giving **$\Lambda_c$ > about 26**, and the smooth form by the steady loss the $T_2$ rule and the eraser look for, giving **$\Lambda_c$ >** 65. The eraser bounds are one-sided 95% limits, with the corrections of Sections 6.3 and 7.3, and the exploratory $T_2$ bound is quoted at the same level. The sharp-form bounds use stricter rules: coherence detected at $5\sigma$ in Test 1, and $\Delta\chi^2 \geq 25$ in Test 2. If every copy of a record that ends as heat counts, the many-copy eraser (Section 7) shows that collapse takes more than about 58 copies on average.

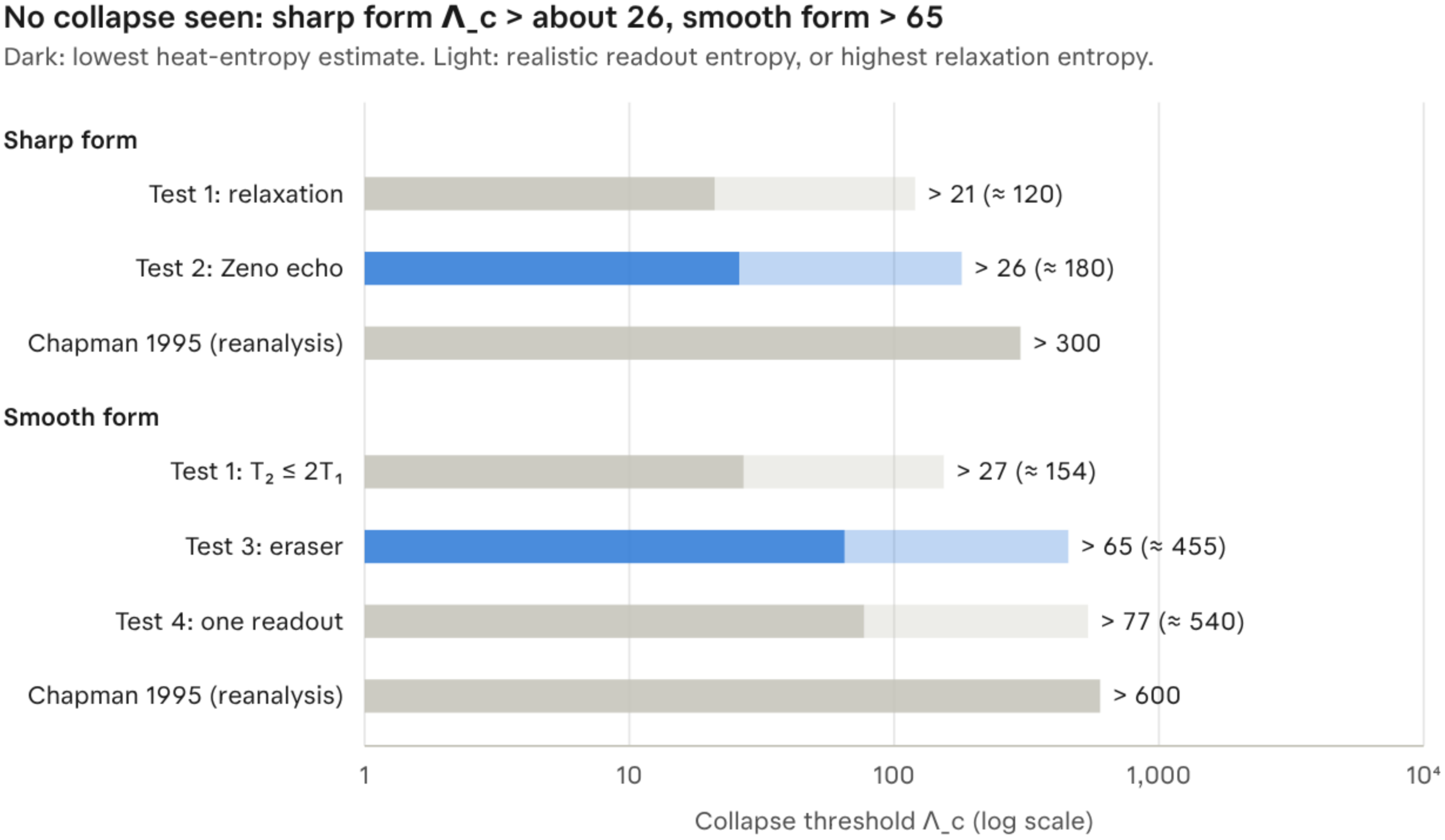

**Figure 5.** Values of $\Lambda_c$ excluded by each test, for the sharp and smooth forms. Each bar starts at 1 and ends at the bound: the dark part holds for the lowest heat-entropy estimate, the light part only for the realistic readout entropy or the highest relaxation entropy. Values above the bars are not yet tested. The warm-copy result of Test 4 is not shown, because it is a number of copies rather than a value of $\Lambda_c$ (Section 7, Figure 4). The one-readout condition of Test 4 repeats Test 3 on other qubits. The two gray bars marked “reanalysis” are indicative bounds from an earlier atom-interferometer experiment (Section 8), not from our pre-registered tests.

**What the tests exclude.** The tests exclude, up to the bounds above, an additional collapse of the superposition caused by irreversible records. They do not distinguish an ordinary collapse when the helper qubit A is read from no collapse at all: standard quantum mechanics gives $r = 1$ in the erasers either way, because reading A earlier or later does not change the statistics of S and C.

**Bounds from existing experiments.** Because the weight of a record grows with the heat it leaves, older interference experiments with optical photons also constrain the model: a photon absorbed in a room-temperature wall carries $s \approx 80$, against 1.4–24 for the records in our tests. The clearest case is Chapman et al. [1995]. Each sodium atom in an interferometer scattered one 589 nm photon. At a path separation of half a wavelength the photon told the paths apart almost completely ($F \approx 0.15$ for the dipole emission pattern, so $d \approx 3.8$ and $\Lambda \approx 300$), yet selecting atoms by their recoil restored over 60% of the lost contrast [Chapman 1995, thesis]. A sharp collapse below $\Lambda_c \approx 300$ would have left nothing to restore, and the smooth form needs $\Lambda_c \gtrsim 600$ (Figure 5). Both numbers are conservative: they compare the restored contrast with full contrast, whereas standard quantum mechanics predicts somewhat less after recoil selection, so the restoration relative to the prediction was larger still. Thermal emission from hot C70 molecules [Hackermüller et al. 2004] and multi-photon scattering [Kokorowski et al. 2001] point the same way, more weakly. These reanalyses are not pre-registered and rest on published summaries without error bars, so we treat them as indicative; taken at face value they raise the sharp-form bound about twelvefold and the smooth-form floor about ninefold. None of them made warm digital copies of the which-path record before the interference was recovered, so the warm-copy bound of Section 7 stands on its own.

**In information terms.** At $D = 18$ (the Test 2 bound, Section 5) the records hold all but about $10^{-8}$ of a full bit about the qubit, so any sharp collapse that needs less than one bit of heat-producing record is excluded.

**Existing proposals.** The bounds rule out the low end of the family, not the published proposals as stated. Information-Triggered Collapse [Ivezic 2022/2026] leaves its threshold unspecified; most of the values it tries out as illustrations, from about $10^3$ to $10^{45}$ bits, are far beyond our tests. Entropy-Induced Collapse [Koizumi 2025] is the closest to ours in its trigger: interference is lost once the von Neumann entropy of the environment passes a threshold, put at about 0.8 to 5 $k_B$ for superconducting qubits and shifted by error correction and noise. As defined, that entropy does not separate records that tell the branches apart and have become heat from other entropy, so our bounds do not translate to it directly. The versions we read offer simulations and proposed experiments, but no bound from data. The first leaves open whether the collapse is real; a later supplement calls it objective. Tariq [2025] describes ordinary decoherence rather than a real collapse. Bit-Collapse Theory [Batori 2026] treats collapse as observer-relative rather than as a change to the dynamics, so our bounds do not apply to it; its author closed the project in July 2026 and no longer considers its empirical claims supported (project website). Other proposals [Lyoubi-Idrissi 2026; Li 2026] define no heat-based trigger; Li estimates a lower limit on that model’s own constant from published interference data. Closest in method, Rahnama [2026] proposes measuring the heat of record formation in circuit QED with matched on and off arms; it targets that heat rather than collapse, and would complement the bounds here. The main value of this work is a template: a precise model, cheap tests and pre-registered rules that any such proposal can be held to.

**Can the model still make a measurement definite?** A single readout pulse tells the qubit's states apart with $d = SNR^2 / (2\eta)$, with $\eta$ defined as in Section 2.2. The signal-to-noise ratio SNR follows from the readout error that is due to overlap alone, about 0.2–0.3% on ibm_kingston. The measurement efficiency $\eta$ is not published for IBM's systems. In comparable chains it lies between about 0.17 [Bultink et al. 2018] and 0.65, the highest value we know of with a phase-preserving amplifier [Wang et al. 2025]. The two values come from different calibration methods, so 0.65 is indicative; it sets only the lower end of the ranges below. So $d \approx 23–97$. Because the eraser measures $x = s / \Lambda_c$ with the same kind of readout, $s$ cancels. Under the counting of Section 2.2, one readout therefore collapses the smooth form with probability at most $1 - e^{-0.022 d}$, about 40–88%. If warm copies count, each digitized bit carries $d \approx 3.2$, set by its roughly 1% assignment error ($F = 2\sqrt{(0.01 \times 0.99)} \approx 0.2$), so Section 7 means that collapse takes more than about 58 heat-producing copies of the result on average. That is still below the $10^2$–$10^3$ copies we estimate for a typical readout, so the warm-copy rule remains possible. So at this bound, under the counting of Section 2.2, the model cannot reliably make a single superconducting-qubit readout definite. This does not extend to every measurement: detectors that absorb higher-energy quanta, such as visible light, could carry a much larger weight, since one such photon absorbed at room temperature leaves $s \approx 80$. A test that reaches the full weight of a measurement chain could rule it out as an explanation of definite outcomes.

**Limitations.** All clean runs used one device. The eraser bounds rest on two runs on separate layouts (Sections 6.3 and 7), whose designs changed after their pilots. Every bound needs a heat entropy: the unpublished readout efficiency makes floor and realistic values differ sevenfold, the chip temperature behind the relaxation entropy is uncertain fivefold, and the $T_2$ bound rests on the decay measured in a single run. What counts as one quantum inside a room-temperature circuit is also uncertain, so we state the warm-copy bound as a number of copies rather than as a value of $\Lambda_c$. All bounds assume that collapse selects one branch completely (Section 2.3). Freedom from faster-than-light signaling is proved (Appendix A) for the definitions adopted here, which fix each record's weight by the interaction rather than by the carrier's actual state; the model is not yet relativistic, and it takes the Born probabilities as given rather than deriving them.

**Next steps.** Test the warm-copy rule with as many copies as a typical readout makes, 100 or more; measure the readout efficiency, so each bound becomes one number; measure $T_1$ and $T_2$ in the same job; test records with far more heat in trapped ions, which also stay coherent long enough for a record to pass through storage and networks; and, on the theory side, give the model a relativistic form.

# 9. Conclusion

The idea that irreversibility causes collapse can be stated precisely, with one free constant, consistent with every existing experiment we know of, and tested on today's cloud hardware. Of the three things a solution to the measurement problem can give up (that the wavefunction is complete, that it always evolves linearly, that outcomes are definite), it gives up only linear evolution, and only once $\Lambda$ reaches $\Lambda_c$. Because the trigger is the heat produced by the record's carrier, not the energy of the measured states, it applies equally to outcomes of equal energy, such as which path or spin. Three pre-registered tests on superconducting qubits now exclude a sudden collapse below $\Lambda_c \approx 26$, with a Zeno echo replicated on two qubit pairs, and a gradual collapse below $\Lambda_c = 65$, with an eraser in which interference was just as recoverable after part of the which-path record had become heat. Both bounds are conservative, and about seven times higher on a realistic readout entropy. A second eraser that made up to 20 warm, digitized copies of the record found the same, so if every copy that ends as heat counts, collapse takes more than about 58 copies on average. An earlier atom-interferometer experiment, reanalyzed here, points to bounds near 300 for the sudden form and 600 for the gradual form, though less firmly than our pre-registered tests. Together with the weight of a single readout, this leaves the model, under its primary counting rule, unable to make a single superconducting-qubit readout reliably definite; detectors that absorb higher-energy quanta could carry a much larger weight. With each record's weight fixed by the interaction, the model provably cannot signal faster than light (Appendix A); a relativistic form remains open. Because every test agrees with standard quantum mechanics, the bounds do not depend on whether collapse is real: they are numbers that any proposal tying outcomes to irreversibility now has to clear.

# Data and code

All raw counts, calibration snapshots, analysis code, the pre-registrations and their dated addenda are available in a public repository at https://github.com/narasimhamurthy-pasupuleti/irreversible-collapse-bounds. IBM job IDs: Run 2 dbgjj09q260s73btdnv0; Run 8 dbmakqm74qds73drul7g (health), dbmb3n9kbkrc73cp6e8g (echo check), dbmb3q58ft8s738uhofg (main); E1 main dbp7tvs4148s739u3c1g and dbp7vett7fqc7388tppg (pilot IDs in the repository); many-copy eraser (E3) main dbtsloc9po4c73ce839g and dbtsnas9po4c73ce851g. All runs used the free IBM Quantum Open plan: about 15 minutes of QPU time for the relaxation and Zeno-echo runs, 3.5 minutes for the first eraser and about 4 minutes, including pilots and coherence checks, for the many-copy eraser. The views expressed are the author's own and not those of IBM.

# Use of AI tools

Qiskit and Python scripts for circuit construction, transpilation, execution, classical analysis, and plotting were drafted with assistance from Claude (Opus 5.5 and 5.6, Anthropic), which also assisted with preliminary literature searches, protocol refinement, analytical derivations, and text drafting/editing. All experimental protocols, analytical bounds, code, and simulations were directed, re-derived, and independently verified by the author. The protocols for Tests 2–4 were pre-registered and benchmarked on IBM noise-model simulators (with and without simulated collapse) prior to execution on IBM Heron processors. The author takes full responsibility for the content of this paper.

# Appendix A. Why the model cannot signal

**Setting.** Alice and Bob share a state $\rho$ of systems in two separate laboratories. Bob's laboratory holds the system $S$, with preferred basis states $|j\rangle$ (the branches), and its records and carriers. Alice's laboratory holds everything else that may be entangled with them, for example the partner of $S$ in an entangled pair, or a qubit entangled with one of Bob's carriers. *No signaling* means that the probability of every outcome Bob can see does not depend on what Alice does.

**The model, as defined in Section 2.**

1. **Record weights are fixed by the apparatus.** For record $n$, carrier $c_n$'s state given branch $j$ is the state obtained by running Bob's apparatus on $|j\rangle$ with every carrier in its reservoir's equilibrium state. Its distinguishability is $d_{jl} = -2 \ln F$ between branches $j$ and $l$, and the accumulated weight is $\Lambda_{jl} = \Sigma s \times d$ over records so far. These numbers depend on the apparatus, not on the state being processed.
2. **The threshold does not depend on the state.** Each run carries a collapse threshold $\Lambda_{th}$ (a value of $\Lambda$, unrelated to the temperature $T$ of Section 2.2), assigned when the system is prepared: fixed at $\Lambda_c$ in the sharp form, exponential with mean $\Lambda_c$ in the smooth form.
3. **Collapse projects onto groups of branches.** After each record, branches $j$ and $l$ stay joined while $\Lambda_{jl} < \Lambda_{th}$; the groups $G$ of joined branches are worked out using every possible branch of $S$, whether or not it is present in a given run, so the grouping depends only on the apparatus and $\Lambda_{th}$. Collapse picks one group with Born probability and applies its projector $P_G$ on $S$.

**Theorem.** For any shared state and anything Alice does, in any order, the probability of each of Bob's outcomes is independent of Alice's actions.

**Proof.**

1. For fixed $\Lambda_{th}$, one collapse averaged over its outcomes turns $\rho$ into $\Sigma_G P_G \rho P_G$. By rules 1 and 3 the groups are fixed, so this is a fixed, linear, trace-preserving operation that acts on S alone.
2. For fixed $\Lambda_{th}$, Bob's whole procedure (his unitaries, the records, the collapses and his readouts, possibly chosen from earlier outcomes) is a chain of fixed local operations. For outcome $x$ it is a fixed linear map $E_x^{(\Lambda_{th})}$ on Bob's systems. Averaging over $\Lambda_{th}$ with weights that do not depend on the state (rule 2) gives $E_x$, which is still fixed and linear.
3. Bob sees $x$ with probability $p(x) = tr[E_x(\rho_B)]$, where $\rho_B$ is Bob's reduced state. Anything Alice does, averaged over her outcomes, acts on her systems alone and leaves $\rho_B$ unchanged, and operations in different laboratories commute. So $p(x)$ does not depend on Alice's choice. If Alice's laboratory also contains records and collapses, the same argument applies with the roles swapped. ∎

**What the proof needs.** It uses all three rules. If $d$ were computed from a carrier's actual state, the groups in step 1 would depend on the state; a carrier entangled with Alice's system would then let her choice of measurement change Bob's statistics. The proof is non-relativistic: it takes the order of records in Bob's laboratory as given.